\documentclass[
 reprint,
 amsmath,amssymb,
 aps, groupedaddress,
 longbibliography
]{revtex4-2}

\usepackage{graphicx}
\usepackage{dcolumn}
\usepackage{bm}
\usepackage{xcolor}
\usepackage{braket}
\usepackage{mathtools}
\usepackage{hyperref}
\usepackage{booktabs}

\begin{document}

\title{Reference-Specific Quantum Flow States in a Dual-Space Variational Framework}

\author{Bhumika Jayee}
\affiliation{%
  Integrated Discovery Sciences Directorate,
  Pacific Northwest National Laboratory, Richland, Washington, 99354, USA
}

\author{Vibin Abraham}
\affiliation{%
  Integrated Discovery Sciences Directorate,
  Pacific Northwest National Laboratory, Richland, Washington, 99354, USA
}

\author{Bo Peng}
\affiliation{%
  Integrated Discovery Sciences Directorate,
  Pacific Northwest National Laboratory, Richland, Washington, 99354, USA
}

\author{Nicholas P. Bauman}
\affiliation{%
  Integrated Discovery Sciences Directorate,
  Pacific Northwest National Laboratory, Richland, Washington, 99354, USA
}

\author{Karol Kowalski}
\email{karol.kowalski@pnnl.gov}
\affiliation{%
  Integrated Discovery Sciences Directorate,
  Pacific Northwest National Laboratory, Richland, Washington, 99354, USA
 }
 \affiliation{%
  Department of Physics, University of Washington, Seattle, Washington 98195, USA
 }


\begin{abstract} 
The accurate description of strongly correlated many-body systems remains a major challenge for both classical and quantum computing. In this work, we introduce the dual-space quantum flow (DS-QFlow) formalism, which combines the dimensionality reduction capabilities of the quantum flow (QFlow) approach with the variational flexibility of dual-space nonorthogonal configuration interaction (DS-NOCI). The central idea of DS-QFlow is to describe strongly correlated states through a series of independent, reference-specific single-reference QFlow simulations that probe different regions of the target Hilbert space. The resulting correlated states are combined with a classically accessible reference manifold through a generalized eigenvalue problem, enabling the variational integration of complementary correlation effects. An important feature of the proposed formalism is the separation of quantum resource requirements associated with cluster amplitude optimization in reduced-dimensionality active spaces from those associated with the evaluation of Hamiltonian and overlap matrix elements in the target space. The performance of DS-QFlow is assessed through classical simulations of a linear H$_6$ chain, the N$_2$ molecule, and a half-filled six-site Fermi–Hubbard model across weakly and strongly correlated regimes. For N$_2$, sub-millihartree accuracy relative to full configuration interaction is achieved across all considered bond lengths using eight reference determinants and only five correlated QFlow states. For the Fermi–Hubbard model, DS-QFlow maintains near-unity ground-state fidelities (defined in terms of overlaps with exact wave function) even in the strongly correlated regime, reaching a fidelity of 0.998 at U/t = 10. These results demonstrate the potential of DS-QFlow to describe strongly correlated many-body states using relatively simple single-reference simulations and establish a foundation for the selective generation of correlated states in future hybrid quantum–classical implementations.
\end{abstract}

\maketitle

\section{Introduction}

Predictive simulations of correlated many-body systems require both an accurate treatment of electron correlation and strategies for effectively exploiting emerging quantum computing capabilities. 
\cite{feynman2018simulating,lloyd1996universal,childs2009universal,nielsen2010quantum,cirac2012goals,georgescu2014quantum,gross2017quantum,babbush2018low,low2019hamiltonian,altman2021quantum,huang2020predicting,daley2022practical,alexeev2024quantum}. 
Strongly correlated electronic states, characterized by significant contributions from multiple electronic configurations, are of fundamental importance in chemistry and materials science, yet their accurate description remains a major challenge for classical computing. Although quantum algorithms offer a promising avenue for addressing these challenges, their direct application to realistic systems remains prohibitively expensive in terms of quantum resource requirements.
Quantum phase estimation 
\cite{wecker2014gate,wiebe2016efficient,santagati2018witnessing,mcardle2020quantum,Aspuru-Guzik2005,klymko2022real}
can describe such states with controlled accuracy, but requires deep circuits and, in practice, fault-tolerant hardware. Variational approaches such as the variational quantum eigensolver (VQE)
\cite{peruzzo2014vqe,mcclean2016theory,romero2018strategies,Kandala2017,Kandala2019,weaving2025contextual}
provide shallower circuits, but their accuracy depends on the chosen ansatz and requires navigating complex optimization landscapes to obtain the chosen parameters. Thus, a central problem is to balance accuracy, circuit cost, and optimization complexity. Nonorthogonal subspace methods offer one route to chieve this balance.


Nonorthogonal subspace-diagonalization approaches, such as
nonorthogonal configuration interaction (NOCI)
\cite{malmqvist1986calculation,thom2009hartreefock,sundstrom2014noci,
mayhall2014sfnoci,yost2016size,burton2019noci,burton2020nocipt2,
jimenez2013multi,sun2024selected}, combine several approximate
quantum states in a compact variational space. Several quantum
algorithms adopt this strategy by building a variational subspace
from nonorthogonal states. 
The nonorthogonal variational quantum eigensolver (NOVQE) diagonalizes the Hamiltonian in a space of independently parameterized quantum states~\cite{huggins2020nonorthogonal} and has been shown to systematically increase wave-function complexity and improve fidelity with the true ground state relative to VQE using a single-reference-state ansatz. However, this comes at the cost of many more measurements. The nonorthogonal quantum eigensolver (NOQE) was introduced to avoid variational optimization by leveraging domain-specific knowledge from classical quantum chemistry to construct high-quality wave functions. The NOQE approach starts from classically optimized, symmetry-broken Hartree--Fock determinants and constructs correlated quantum states for each reference; their Hamiltonian and overlap matrix elements define a generalized eigenvalue problem~\cite{baek2023noqe,tkachenko2025beyond,ren2026error}. Subsequent work on NOQE has sought to reduce measurement costs and improve robustness using, for example, shadow-based estimation and amplitude-estimation strategies~\cite{ren2026error,ren2026measurementnoqe}. Another class of approaches consists of generator-coordinate-inspired methods (GCIM) that construct overcomplete nonorthogonal many-body bases from excitation generators~\cite{zheng2023quantum,zheng2024gcim}. Together, these approaches show how nonorthogonal subspace diagonalization can combine information from multiple quantum states. However, the challenge that remains has two parts: (1) how to provide additional variation flexibility while maintaining low costs, and (2) how to generate correlated states without requiring prohibitive quantum resources.

To address the first challenge, we recently introduced the dual-space NOCI (DS-NOCI) formulation~\cite{abraham2026toward}, which extends this idea by retaining a classically accessible reference space alongside a correlated space. In the applications studied to date, DS-NOCI outperforms the other NOCI-type approaches considered, particularly in strongly correlated regimes. 
Retaining the reference space offers a further advantage when the correlated states are approximate: the calculation can build on a reliable reference description while using the additional correlation information that those states provide. This suggests a two-tier approach to controlling errors. The many-body formulation can limit the effect of incomplete correlated states, while error-mitigation or error-correction techniques can improve the quantum circuits used to prepare states and evaluate Hamiltonian and overlap matrix elements. Following submission of our original DS-NOCI   manuscript~\cite{abraham2026toward}, a separate related study was submitted that also extends the variational space to include reference states~\cite{izmaylov2026classical}.

To address the second challenge, we turn to the quantum flow (QFlow) formalism~\cite{kowalski2021dimensionality,kowalski2023qflow,kowalski2025resource}, which offers a way to generate correlated states using quantum resources of different scales. QFlow partitions a large problem into coupled active-space calculations linked by effective Hamiltonians. Classical computing resources construct these Hamiltonians, coordinate the flow, and update information shared among active spaces, while quantum processors solve the active-space problems. The register requirement is set by the largest active space, so smaller problems can be distributed across processors and run in parallel. As hardware improves, selected active spaces can be enlarged to capture correlations that smaller calculations cannot resolve.

Recent QFlow applications~\cite{10.1021/acs.jpclett.6c02025} indicate that small active spaces can recover accurate correlation energies for systems dominated by dynamical correlation. They also reveal variations in energy across active spaces that depend on the approximations used to construct the effective Hamiltonians. In earlier QFlow work, these active-space energy variations were analyzed statistically, since their variations are analogous to fluctuations in a canonical ensemble and provide a possible route to harvesting information from many active-space calculations, including in strongly correlated regimes. 
In the present work, rather than employing this post-processing procedure, we generate correlated states for the DS-NOCI formalism through QFlow simulations based on different reference states that sample distinct regions of the target space. In this way, the integration of the DS-NOCI and QFlow approaches provides a framework for describing strongly correlated states through a series of relatively simple single-reference simulations.

The resulting correlated states (hereafter referred to as correlators) may encode complementary information about the structure of the many-body wave function in the target  space, i.e., the space in which the Schrödinger equation is to be solved. However, treating the individual flows independently does not fully exploit the complementary nature of this information.

\begin{figure*}[t]
    \centering
    \includegraphics[width=\linewidth]{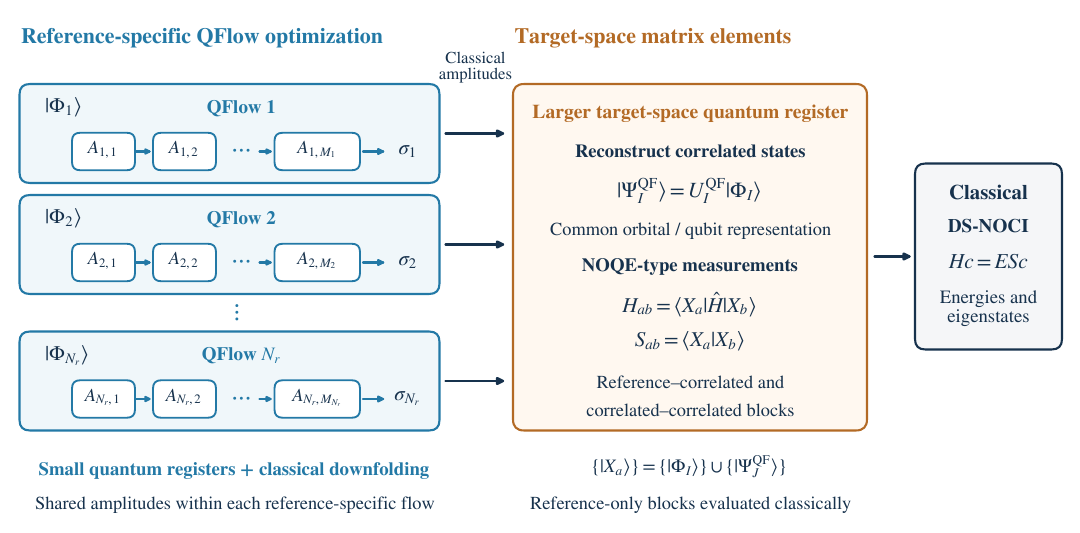}
    \caption{Two scales of quantum resources in DS-QFlow. Reference-specific QFlow calculations determine cluster amplitudes using reduced active-space quantum registers and classical downfolding. These amplitudes define full-space correlated states whose Hamiltonian and overlap couplings are evaluated using larger quantum resources, potentially fault-tolerant processors, through NOQE-type measurement protocols \cite{baek2023noqe} 
    using shadow tomography \cite{ren2026error,huang2020predicting,seif2023shadow}.
    The reference–reference matrix blocks of both the Hamiltonian and overlap matrices can be evaluated using classical computing hardware. Classical diagonalization in the combined reference and correlated space yields the DS-QFlow energies and eigenstates.}
    \label{fig:resources}
\end{figure*}

To overcome this limitation, we combine the resulting states within a unified DS-NOCI variational space by retaining the classically accessible reference manifold, augmenting it with the correlators generated by the individual flows, and evaluating the corresponding Hamiltonian and overlap matrix elements within and between the two manifolds. Solving the resulting generalized eigenvalue problem enables the simultaneous incorporation of contributions from both manifolds into the description of ground and excited states.
We formulate and implement this reference-specific QFlow extension
of DS-NOCI~\cite{abraham2026toward} and refer to the resulting method as dual-space quantum flow (DS-QFlow). Figure~\ref{fig:resources} illustrates the separation between reference-specific amplitude optimization in reduced active spaces and the subsequent variational calculation in the target space. In the present work, we focus exclusively on the description of ground states.

We assess DS-QFlow against full configuration interaction (FCI) to examine how reference selection and correlation strength shape the ground-state description. 
We illustrate the performance of the DS-QFlow approach using a set of representative benchmark systems, including a linear H$_6$ chain, the N$_2$ molecule, and a one-dimensional six-site Fermi–Hubbard model.
The linear H$_6$ chain lets us vary reference composition at a fixed reference count. The N$_2$ bond stretch tests systematic reference-space enlargement and allows the bare and correlated sectors to be varied separately. The half-filled six-site Hubbard ring extends the comparison across interaction strengths, using both energy and ground-state fidelity to assess the resulting states.



\section{Theory and Methodology}
\subsection{Dual-space nonorthogonal configuration interaction}
\label{subsec:ds_noci}

Dual-space nonorthogonal configuration interaction (DS-NOCI)
combines a parent reference manifold with a manifold of
reference-specific correlated states in a single Rayleigh--Ritz
calculation. Its defining feature is that the bare references are retained
explicitly in the variational space alongside the correlated states. The construction is
independent of the particular state-generation procedure and can
therefore augment either perturbative or variational approaches
to correlated-state preparation~\cite{abraham2026toward}.

The DS-NOCI space is built from two sets of states. 
The reference sector is spanned by $N_r$
reference states $\{\lvert\Phi_I\rangle\}_{I=1}^{N_r}$. The
correlated sector is spanned by $N_c$ correlated states
\begin{equation}
    |\Psi_J^{c}\rangle
    =
    \hat{U}_J(\boldsymbol{\theta}_J)\,|\chi_J\rangle,
    \qquad J=1,\ldots,N_c,
    \label{eq:ds_companions}
\end{equation}
where $\hat{U}_J(\boldsymbol{\theta}_J)$ is a
reference-specific correlator acting on some initial state $|\chi_J\rangle$. Each initial state may
coincide with one of the $\lvert\Phi_I\rangle$ or be an unrelated
state, and several correlated states may share an intital state. The reference and initial states may be
Hartree--Fock determinants, broken-symmetry solutions,
spin-recoupled states, or other chemically motivated
configurations. The correlator parameters may be supplied
perturbatively or obtained through iterative optimization.
The reference and correlated sectors are
\begin{equation}
\begin{aligned}
\mathcal{P} &= \operatorname{span}
  \{\lvert\Phi_I\rangle\}_{I=1}^{N_r},\\
\mathcal{Q} &= \operatorname{span}
  \{\lvert\Psi_J^{\mathrm c}\rangle\}_{J=1}^{N_c},
\end{aligned}
\end{equation}
and the combined variational
space is
\begin{equation}
\mathcal{V}_{\mathrm{DS}}=\mathcal{P}+\mathcal{Q}.
\end{equation}
States within and across the two sectors may have nonzero overlaps. The $k$th DS-NOCI state is expanded as
\begin{equation}
\lvert\Psi_k^{\mathrm{DS}}\rangle =
\sum_{I=1}^{N_r} a_I^{(k)}\lvert\Phi_I\rangle
+
\sum_{J=1}^{N_c} b_J^{(k)}\lvert\Psi_J^{\mathrm c}\rangle.
\end{equation}
Let $\mathbf{c}_k$ collect the coefficients in this expansion, and
let $\mathbf{H}$ and $\mathbf{S}$ be the Hamiltonian and overlap
matrices in the combined set of states. Stationarity of the Rayleigh
quotient
\begin{equation}
\mathcal{E}(\mathbf{c}) =
\frac{\mathbf{c}^{\dagger}\mathbf{H}\mathbf{c}}
     {\mathbf{c}^{\dagger}\mathbf{S}\mathbf{c}}
\end{equation}
gives the generalized eigenvalue problem
\begin{equation}
\begin{pmatrix}
\mathbf{H}_{\mathrm{rr}} & \mathbf{H}_{\mathrm{rc}}\\
\mathbf{H}_{\mathrm{cr}} & \mathbf{H}_{\mathrm{cc}}
\end{pmatrix}\mathbf{c}_k
=
E_k^{\mathrm{DS}}
\begin{pmatrix}
\mathbf{S}_{\mathrm{rr}} & \mathbf{S}_{\mathrm{rc}}\\
\mathbf{S}_{\mathrm{cr}} & \mathbf{S}_{\mathrm{cc}}
\end{pmatrix}\mathbf{c}_k.
\label{eq:ds_noci_gevp}
\end{equation}
With $\lvert X_I^{\mathrm r}\rangle=\lvert\Phi_I\rangle$ and
$\lvert X_J^{\mathrm c}\rangle=\lvert\Psi_J^{\mathrm c}\rangle$,
the blocks are
\begin{widetext}
\begin{equation}
    (\mathbf{H}_{xy})_{IJ}
    =
    \langle X_I^x|H|X_J^y\rangle,
    \qquad
    (\mathbf{S}_{xy})_{IJ}
    =
    \langle X_I^x|X_J^y\rangle,
    \qquad x,y\in\{{\rm r},{\rm c}\}.
\end{equation}
\end{widetext}
The cross-sector blocks contain the Hamiltonian and overlap matrix elements between the retained reference and correlated states. For exact matrix elements, $\mathbf{H}$ and $\mathbf{S}$ are Hermitian.

In the noiseless limit, with exact Hamiltonian and overlap matrix elements, the Rayleigh--Ritz
principle gives the following ground-state bound
\begin{equation}
E_0^{\mathrm{DS}} \leq
\min\left\{E_0^{\mathrm{ref}}, E_0^{\mathrm c}\right\},
\label{eq:ds_bound}
\end{equation}
where $E_0^{\mathrm{ref}}$ and $E_0^{\mathrm c}$ are the lowest Ritz
energies in $\mathcal{P}$ and $\mathcal{Q}$, respectively. 

It is important to note that no relation 
between $N_r$ and $N_c$, or between the index sets $I$ and $J$, is
required. However, for convenience, as in our earlier study, the correlated sector is taken to be in
one-to-one correspondence with the reference sector: $N_c=N_r$ and
$|\chi_J\rangle=|\Phi_J\rangle$, so that
$|\Psi_J^{\mathrm c}\rangle=\hat U_J(\boldsymbol\theta_J)|\Phi_J\rangle$
is the correlated partner of $|\Phi_J\rangle$ and the two sectors share
a single index. Calculations that depart from this are identified
explicitly. 


\subsection{Quantum flow formulation}
\label{subsec:qflow}

Quantum flow (QFlow) approximates a target-space
variational problem through coupled optimizations in smaller active spaces~\cite{kowalski2023qflow}. The active-space calculations build a shared pool of cluster amplitudes, which enter the local states and effective Hamiltonians. The starting point for the QFlow algorithm is the unitary coupled-cluster energy functional
\begin{equation}
    E(\sigma)
    =
    \langle\Phi|
    e^{-\sigma} H e^{\sigma}
    |\Phi\rangle,
    \qquad
    \sigma^\dagger=-\sigma,
    \label{eq:qflow_global_energy}
\end{equation}
where $\lvert\Phi\rangle$ is the reference determinant and $\sigma$ is the anti-Hermitian cluster operator in the target orbital space. For each active space $A_i$ $(i=1,\ldots,M)$, the cluster operator is partitioned as 
\begin{equation}
\sigma = \sigma_{\mathrm{int}}(i) + \sigma_{\mathrm{ext}}(i),
\label{eq:qflow_partition}
\end{equation}
where $\sigma_{\mathrm{int}}(i)$ contains the excitation and de-excitation terms whose orbital indices all lie in $A_i$, and $\sigma_{\mathrm{ext}}(i)$ contains the remaining terms.
Given a collection of active spaces $\{A_i\}_{i=1}^{M}$, QFlow approximates the target-space cluster operator $\sigma$ by collecting internal terms across these spaces,
\begin{equation}
    \sigma
    \simeq
    \widetilde{\sum}_{i=1}^{M}
    \sigma_{\mathrm{int}}(i).
    \label{eq:qflow_operator_pool}
\end{equation}
The tilde indicates that each distinct term is counted once in the shared pool, even when it appears in several active spaces. In the following, $\sigma$ denotes the cluster operator retained in this shared pool, and its
internal and external parts are defined within that pool.

Using an active-space-specific  rank-$n_{\mathrm{T}}$ Trotter decomposition, we  define auxiliary operator $G^{(n_{\mathrm{T}})}(i)$:
\begin{equation}
    G^{(n_{\mathrm{T}})}(i)
    =
    \left(
        e^{\sigma_{\mathrm{ext}}(i)/n_{\mathrm{T}}}
        e^{\sigma_{\mathrm{int}}(i)/n_{\mathrm{T}}}
    \right)^{n_{\mathrm{T}}-1}
    e^{\sigma_{\mathrm{ext}}(i)/n_{\mathrm{T}}}.
\end{equation}
Let $P=\lvert\Phi\rangle\langle\Phi\rvert$ project onto the
reference determinant, and let $Q_{\mathrm{int}}(i)$ project onto the excited determinants generated from $\lvert\Phi\rangle$ by excitations within $A_i$. The sum $P+Q_{\mathrm{int}}(i)$ therefore projects onto the many-electron space associated with $A_i$. The corresponding local state and effective Hamiltonian are
\begin{widetext}
\begin{eqnarray}
    &|\Psi_{\mathrm{int}}(i,n_{\mathrm{T}})\rangle
    =
    e^{\sigma_{\mathrm{int}}(i)/n_{\mathrm{T}}}|\Phi\rangle,
    &
    \label{bb1} \\
    &
    H^{\mathrm{eff}}(i,n_{\mathrm{T}})
     =
    (P+Q_{\rm int}(i))
    \left[G^{(n_{\mathrm{T}})}(i)\right]^{-1} \;
    H \;
    G^{(n_{\mathrm{T}})}(i)(P+Q_{\rm int}(i))\;,
    &
    \label{eq:qflow_heff}
\end{eqnarray}
\end{widetext}
QFlow is then expressed through the coupled functionals
\begin{equation}
    E(i)
    =
    \langle\Psi_{\mathrm{int}}(i,n_{\mathrm{T}})|
    H^{\mathrm{eff}}(i,n_{\mathrm{T}})
    |\Psi_{\mathrm{int}}(i,n_{\mathrm{T}})\rangle.
    \label{eq:qflow_local_energy}
\end{equation}
The local functionals are coupled through the shared amplitude pool. At finite $n_{\mathrm T}$, the Trotter approximation can give different local energies because the internal--external partition depends on the active space~\cite{kowalski2023qflow, jayee2026sd}. The accuracy of QFlow depends on the choice of active spaces, the excitation ranks retained in the shared amplitude pool, and the Trotter approximation used in the local energy functionals.

The present calculations use a single Trotter step $n_{\mathrm{T}}=1$, for which the downfolded Hamiltonian simplifies to
\begin{equation}
    H^{\mathrm{eff}}(i,1)
    =
    (P+Q_{\rm int}(i))
    e^{-\sigma_{\mathrm{ext}}(i)}
    H
    e^{\sigma_{\mathrm{ext}}(i)}
    (P+Q_{\rm int}(i)).
    \label{ww2}
\end{equation}
In the following, we write $H^{\mathrm{eff}}(i)$ for $H^{\mathrm{eff}}(i,1)$. Each excitation amplitude is assigned to the first active space in the sweep order that contains all its orbital indices. During a local update, the amplitudes assigned to that space are varied while
the remaining amplitudes are held fixed. Accepted updates enter the shared amplitude pool before the next active space is processed. 

The benchmark calculations use $(4e,4o)$ local active spaces, each containing two occupied and two virtual spatial orbitals. Under the Jordan--Wigner transformation, the eight corresponding spin orbitals map to eight qubits per local problem. The local optimizations were performed classically using the sequential sweep protocol described
in Sec.~\ref{sec:computational_details}. The amplitudes accumulated for each parent reference are used to reconstruct its target-space correlated state, as described in the following subsection.

\subsection{Dual-space quantum flow}
\label{subsec:ds_qflow}

The dual-space quantum flow (DS-QFlow) framework uses reference-specific QFlow calculations to generate the correlated states for DS-NOCI. Each QFlow is optimized independently and yields a separate pool of cluster amplitudes. Selected target-space states reconstructed from these amplitudes are then combined with the retained parent determinants in a common Rayleigh--Ritz calculation.

Let $\mathcal{P}$ be the span of the $N_r$ normalized parent determinants $\{\lvert\Phi_I\rangle\}_{I=1}^{N_r}$, as in Sec.~\ref{subsec:ds_noci}. The parent determinants and reconstructed QFlow states belong to the same target many-electron Hilbert space. For a parent determinant $\lvert\Phi_I\rangle$ selected for QFlow optimization, the formulation in Sec.~\ref{subsec:qflow} is applied to the collection of active spaces $\{A_I(\mu_I)\}_{\mu_I=1}^{M_I}$. The corresponding retained anti-Hermitian cluster operator is
\begin{equation}
    \sigma_I
    =
    \widetilde{\sum}_{\mu_I=1}^{M_I}
    \sigma_{I,\mathrm{int}}(\mu_I),
    \qquad
    \sigma_I^\dagger=-\sigma_I.
    \label{eq:dsqflow_cluster}
\end{equation}
For each active space $A_I(\mu_I)$, the retained cluster operator is partitioned as in Sec.~\ref{subsec:qflow},
\begin{equation}
    \sigma_I
=
    \sigma_{I,\mathrm{int}}(\mu_I)
    +
    \sigma_{I,\mathrm{ext}}(\mu_I).
\end{equation}
The internal part contains the terms whose orbital indices all lie in $A_I(\mu_I)$. The external part contains the remaining terms in the amplitude pool for reference $I$ and enters the effective Hamiltonian for that active space.
For the single-step Trotter approximation in Eq.~\eqref{ww2}, let
$P_I=\lvert\Phi_I\rangle\langle\Phi_I\rvert$ project onto the parent
determinant. Let $Q_{I,\mathrm{int}}(\mu_I)$ project onto the excited
determinants generated from $\lvert\Phi_I\rangle$ by excitations
within $A_I(\mu_I)$. The corresponding effective Hamiltonian is
\begin{widetext}
\begin{equation}
H_I^{\mathrm{eff}}(\mu_I)
=
\bigl(P_I+Q_{I,\mathrm{int}}(\mu_I)\bigr)
e^{-\sigma_{I,\mathrm{ext}}(\mu_I)}
H
e^{\sigma_{I,\mathrm{ext}}(\mu_I)}
\bigl(P_I+Q_{I,\mathrm{int}}(\mu_I)\bigr).
\label{eq:dsqflow_heff}
\end{equation}
\end{widetext}

The local energy functional for active space $A_I(\mu_I)$ is
\begin{equation}
E_I(\mu_I)
=
\langle\Phi_I\rvert
e^{-\sigma_{I,\mathrm{int}}(\mu_I)}
H_I^{\mathrm{eff}}(\mu_I)
e^{\sigma_{I,\mathrm{int}}(\mu_I)}
\lvert\Phi_I\rangle.
\label{eq:dsqflow_local}
\end{equation}
The amplitudes in each reference-specific pool are updated using
the sweep protocol described in Sec.~\ref{sec:computational_details}.

The amplitudes obtained for reference $I$ define a correlated state in the target space,
\begin{equation}
\lvert\Psi_I^{\mathrm c}\rangle
=
\lvert\Psi_I^{\mathrm{QF}}\rangle
=
U_I^{\mathrm{QF}}\lvert\Phi_I\rangle,
\qquad
U_I^{\mathrm{QF}}=e^{\sigma_I},
\label{eq:dsqflow_companion}
\end{equation}
where $\sigma_I$ is assembled from the full saved amplitude pool for that reference. The reconstructed state is used to evaluate matrix elements of the target-space Hamiltonian $H$ in DS-NOCI problem given by Eq.(\ref{eq:ds_noci_gevp}). Its expectation value can differ from the local energies $E_I(\mu_I)$, which are evaluated with the corresponding active-space effective Hamiltonians.

Let $\mathcal{I}_{\mathrm{QF}}$ denote the parent labels of the
reconstructed QFlow states retained for diagonalization. These
states span the correlated sector
\begin{equation}
\mathcal{Q}_{\mathrm{QF}}
=
\operatorname{span}
\{\lvert\Psi_J^{\mathrm{QF}}\rangle\}_{J\in\mathcal{I}_{\mathrm{QF}}}.
\label{pwwp}
\end{equation}
The DS-QFlow variational space is
\begin{equation}
\mathcal{V}_{\mathrm{DS-QF}}
=
\mathcal{P}+\mathcal{Q}_{\mathrm{QF}},
\end{equation}
and the $k$th DS-QFlow state is expanded as
\begin{equation}
\lvert\Psi_k^{\mathrm{DS-QF}}\rangle
=
\sum_{I=1}^{N_r} a_I^{(k)}\lvert\Phi_I\rangle
+
\sum_{J\in\mathcal{I}_{\mathrm{QF}}}
b_J^{(k)}\lvert\Psi_J^{\mathrm{QF}}\rangle.
\end{equation}

The DS-QFlow energies and coefficients are obtained by solving
the generalized eigenvalue problem in Eq.~\eqref{eq:ds_noci_gevp}
using the retained parent determinants and reconstructed QFlow
states. The reference--correlated matrix elements are
\begin{align}
H_{\mathrm{rc},IJ}
&= \langle\Phi_I\rvert H U_J^{\mathrm{QF}}\lvert\Phi_J\rangle,
\label{ggq1}\\
S_{\mathrm{rc},IJ}
&= \langle\Phi_I\rvert U_J^{\mathrm{QF}}\lvert\Phi_J\rangle,
\label{ggq2}
\end{align}
where $I=1,\ldots,N_r$ and $J\in\mathcal{I}_{\mathrm{QF}}$.
The correlated--correlated matrix elements are
\begin{align}
H_{\mathrm{cc},IJ}
&= \langle\Phi_I\rvert (U_I^{\mathrm{QF}})^\dagger
H U_J^{\mathrm{QF}}\lvert\Phi_J\rangle,
\label{ggq3}\\
S_{\mathrm{cc},IJ}
&= \langle\Phi_I\rvert (U_I^{\mathrm{QF}})^\dagger
U_J^{\mathrm{QF}}\lvert\Phi_J\rangle,
\label{ggq4}
\end{align}
where $I,J\in\mathcal{I}_{\mathrm{QF}}$.
Since $U_I^{\mathrm{QF}}$ is unitary and the parent determinants are
normalized, $H_{\mathrm{cc},II}$ gives the energy of the corresponding
reconstructed QFlow state. These diagonal elements provide the
individual-state energies reported in the benchmarks.

The Rayleigh--Ritz bound in Eq.~\eqref{eq:ds_bound} applies to
$\mathcal{V}_{\mathrm{DS-QF}}$ with $\mathcal{Q}$ replaced by
$\mathcal{Q}_{\mathrm{QF}}$, under the conditions stated in
Sec.~\ref{subsec:ds_noci}. Also, this derivation assumes a one-to-one correspondence between the two
sectors. This is a simplification of the notation, not a
requirement of the method. The DS-NOCI space of Sec.~\ref{subsec:ds_noci}
allows the reference and correlated sectors to be chosen independently with independent indexing of the two sectors.

\section{Computational Details}
\label{sec:computational_details}

\subsection{Benchmark systems and parent reference spaces}
The benchmark systems are the linear H$_6$ chain, N$_2$, and the half-filled six-site Hubbard ring. All benchmarks treat six electrons in a target space of six spatial orbitals. The parent references used in these calculations are closed-shell determinants, denoted by $\lvert\Phi_I\rangle$. A configuration $(\phi_i)^2(\phi_j)^2(\phi_k)^2$ denotes double occupation of spatial orbitals $i$, $j$, and $k$, with the remaining orbitals unoccupied. The orbital indices run from 0 to 5, and the reference count denotes the number of parent determinants.

\noindent\textit{Linear H$_6$ chain.} The linear H$_6$ chain was treated in the STO-3G basis at uniform nearest-neighbor separations of 1.5, 2.0, 2.5, and 3.0 bohr. Table~\ref{tab:h6_refs} defines the parent reference sets. At each reference count, the A and B sets differ by one determinant, allowing reference composition to be varied at fixed reference count.

\begin{table}[t]
\centering
\small
\caption{H$_6$ reference sets. Each listed configuration denotes
a closed-shell determinant; unlisted spatial orbitals are unoccupied.}
\label{tab:h6_refs}
\begin{tabular}{ll}
\hline
Set & Configurations \\
\hline
1-ref & $(\phi_0)^2(\phi_1)^2(\phi_2)^2$ \\[3pt]

2-A & $(\phi_0)^2(\phi_1)^2(\phi_2)^2$,
      $(\phi_0)^2(\phi_1)^2(\phi_3)^2$ \\[3pt]

2-B & $(\phi_0)^2(\phi_1)^2(\phi_2)^2$,
      $(\phi_3)^2(\phi_4)^2(\phi_5)^2$ \\[3pt]

4-A & $(\phi_0)^2(\phi_1)^2(\phi_2)^2$,
      $(\phi_0)^2(\phi_1)^2(\phi_3)^2$, \\
    & $(\phi_0)^2(\phi_2)^2(\phi_4)^2$,
      $(\phi_1)^2(\phi_2)^2(\phi_5)^2$ \\[3pt]

4-B & $(\phi_0)^2(\phi_1)^2(\phi_2)^2$,
      $(\phi_3)^2(\phi_4)^2(\phi_5)^2$, \\
    & $(\phi_0)^2(\phi_2)^2(\phi_4)^2$,
      $(\phi_1)^2(\phi_2)^2(\phi_5)^2$ \\
\hline
\end{tabular}
\end{table}

\begin{figure}[t]
  \centering
  \includegraphics[width=\columnwidth]{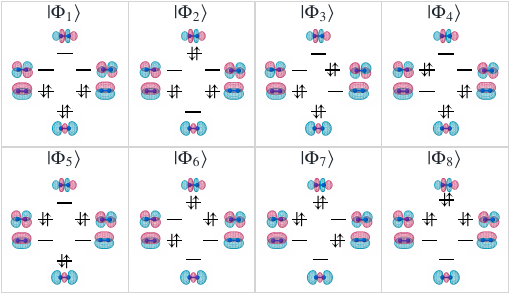}
  \caption{Orbital occupations of the closed-shell parent determinants
for N$_2$ in the STO-6G $(6e,6o)$ target space. The bonding--antibonding
pairs $(\pi_y,\pi_y^*)$, $(\pi_x,\pi_x^*)$, and $(\sigma_g,\sigma_u^*)$
are grouped at left, right, and center, respectively. Vertical positions
are schematic, and paired arrows indicate double occupation. The
cumulative $N_r$-reference set contains the first $N_r$ determinants
in numerical order, beginning with the fully bonding determinant
$\lvert\Phi_1\rangle$, for $N_r=1,2,5,7,8$.}
  \label{fig:n2_references}
\end{figure}

\noindent\textit{N$_2$ bond stretching.}
The N$_2$ calculations used the STO-6G basis at internuclear separations of 1.1, 1.5, 2.0, and 2.5~\AA. Symmetry-adapted restricted Hartree--Fock (RHF) orbitals were generated with the molecular axis along $z$. The four lowest-energy doubly occupied orbitals were frozen, leaving a $(6e,6o)$ target space. At each geometry, the retained orbitals were indexed in the order $(\pi_y,\pi_x,\sigma_g,\pi_x^*,\pi_y^*,\sigma_u^*)$. Each parent determinant doubly occupies one member of each bonding--antibonding pair. Figure~\ref{fig:n2_references} shows the occupation patterns and defines the order in which the determinants enter the cumulative reference sets.

\noindent\textit{Half-filled Hubbard ring.}
The Hubbard model consists of six electrons on a six-site ring with periodic boundary conditions. The Hamiltonian~\cite{Hubbard1963} is
\begin{equation}
\hat H =
-t\sum_{\langle i,j\rangle,\sigma}
\left(
\hat a_{i\sigma}^{\dagger}\hat a_{j\sigma}
+\hat a_{j\sigma}^{\dagger}\hat a_{i\sigma}
\right)
+ U\sum_i \hat n_{i\uparrow}\hat n_{i\downarrow},
\end{equation}
where each nearest-neighbor bond is counted once, $t$ is the hopping amplitude, and $U$ is the on-site repulsion. The scan covers integer values of $U/t$ from 1 to 10, at a fixed $t$ = 1. The same real canonical RHF orbital basis was used throughout the scan. For the uniform half-filled ring, the RHF Fock matrix differs from the hopping matrix by a uniform diagonal shift. The orbital basis was therefore obtained by diagonalizing the hopping matrix, with a fixed choice of orbitals within each degenerate eigenspace.

Table~\ref{tab:hubbard_refs} defines the parent reference sets. The 10-reference set contains the baseline determinant and all nine single-pair substitutions. Including the nine double-pair substitutions and the triple-pair substitution completes the closed-shell space of $\binom{6}{3}=20$ determinants. This space lies within the $\binom{6}{3}^{2}=400$-dimensional $N_\alpha=N_\beta=3$ sector used for FCI.

\begin{table}[t]
\centering
\small
\caption{Hubbard reference sets. Each listed configuration denotes
a closed-shell determinant with double occupation of the indicated
spatial orbitals.}
\label{tab:hubbard_refs}
\begin{tabular}{ll}
\hline
Set & Configurations \\
\hline
1-ref & $(\phi_0)^2(\phi_1)^2(\phi_2)^2$ \\[3pt]

2-ref & $(\phi_0)^2(\phi_1)^2(\phi_2)^2$,
        $(\phi_0)^2(\phi_1)^2(\phi_3)^2$ \\[3pt]

5-ref & $(\phi_0)^2(\phi_1)^2(\phi_2)^2$,
        $(\phi_0)^2(\phi_1)^2(\phi_3)^2$, \\
      & $(\phi_0)^2(\phi_1)^2(\phi_4)^2$,
        $(\phi_0)^2(\phi_2)^2(\phi_3)^2$, \\
      & $(\phi_0)^2(\phi_2)^2(\phi_4)^2$ \\[3pt]

6-ref & 5-ref configurations plus
        $(\phi_3)^2(\phi_4)^2(\phi_5)^2$ \\[3pt]

10-ref & 1-ref configuration and all nine \\
       & single-pair substitutions \\[3pt]

20-ref & All 20 closed-shell configurations \\
\hline
\end{tabular}
\end{table}

\subsection{QFlow optimization and DS-QFlow diagonalization}
For each parent determinant, a separate pool of single- and double-excitation amplitudes was initialized to zero. The local active spaces were constructed by selecting two of the three occupied and two of the three virtual spatial orbitals relative to that determinant, yielding nine $(4e,4o)$ active spaces per reference. A sweep consisted of one sequential pass through these spaces, with accepted amplitude updates carried forward in the reference-specific pool. Local optimizations were performed classically using fixed-step updates based on the commutator gradient estimate~\cite{kowalski2023qflow}. Each reference-specific flow was run for a fixed budget of 20 sweeps.

Each target-space QFlow state was reconstructed by applying $e^{\sigma_I}$ to its parent determinant $\lvert\Phi_I\rangle$, where $\sigma_I$ was assembled from the saved single and double excitation amplitudes for that reference. Endpoint comparisons use the amplitudes from sweep 20, while sweep histories use the amplitudes saved at each plotted sweep. Unless otherwise specified, the DS-QFlow variational space contains the parent determinants and
one reconstructed QFlow state per parent. The Hamiltonian and overlap matrices were evaluated in this combined variational space. The resulting generalized eigenvalue problem was solved using canonical orthogonalization, retaining overlap eigenvectors with eigenvalues greater than $10^{-6}$.

The label ``QFlow state only ($\Phi_1$)'' denotes the target-space Hamiltonian expectation value of the reconstructed QFlow state generated from the parent determinant $\lvert\Phi_1\rangle$. The one-reference DS-QFlow energy is obtained by diagonalization in the space spanned by the parent determinant and its reconstructed QFlow state.

\subsection{Benchmark energies}
\label{subsec:fixed_state_comparisons}
FCI benchmark energies were obtained in the same target space and with the same Hamiltonian as the corresponding DS-QFlow calculations. Energy errors are defined as $\Delta E=E-E_{\mathrm{FCI}}$ and are
reported in m$E_{\mathrm h}$ for the molecular benchmarks. For the Hubbard ring, total energies and errors are reported as $E/t$ and $\Delta E/t$, respectively. We also compare DS-Qflow with DS-NOCI to assess the effect of the correlated-state construction within the dual-space framework. 

For the three systems, the correlated sector is taken to be in one-to-one correspondence with the reference sector, as discussed in Sec.~\ref{subsec:ds_noci}. In addition, for N$_2$, we explore when this restriction is lifted such that $N_c \neq N_r$. The selected states were fixed across subsets at each bond length or interaction strength, and the generalized eigenvalue problem was solved in each subset.


\section{Results and Discussion}
We assess how the composition of the reference sector and correlated sector based on QFlow states affects the ground-state energy estimation in DS-QFlow. The H$_6$, N$_2$, and the half-filled Hubbard ring systems at both weakly and strongly correlated regimes are used to assess the accuracy and fidelity of the DS-QFlow states. 

\subsection{H$_6$ chain: dependence on reference composition}
\label{subsec:H6}
The linear H$_6$ chain is used to test how both the identity and the number of parent determinants affect DS-QFlow. The A and B sequences in Table~\ref{tab:h6_refs} were designed to separate these effects. All sets share the baseline determinant $(\phi_0)^2(\phi_1)^2(\phi_2)^2$. Set 2-A adds a second determinant, $(\phi_0)^2(\phi_1)^2(\phi_3)^2$, which moves one occupied pair into the lowest-energy virtual orbital and is the more chemically natural extension of the baseline. Set 2-B instead adds the fully occupation-reversed determinant $(\phi_3)^2(\phi_4)^2(\phi_5)^2$, representing a much larger change in orbital occupation from the baseline determinant. Adding the same two single-pair-substituted determinants to 2-A and 2-B gives 4-A and 4-B, respectively. So the A/B contrast isolates the effect of changing a single determinant--companion pair, while the 2-to-4 comparison tests whether further enlargement still helps once that choice has been made.


\begin{figure*}[t]
\centering
\includegraphics[width=0.9\textwidth]{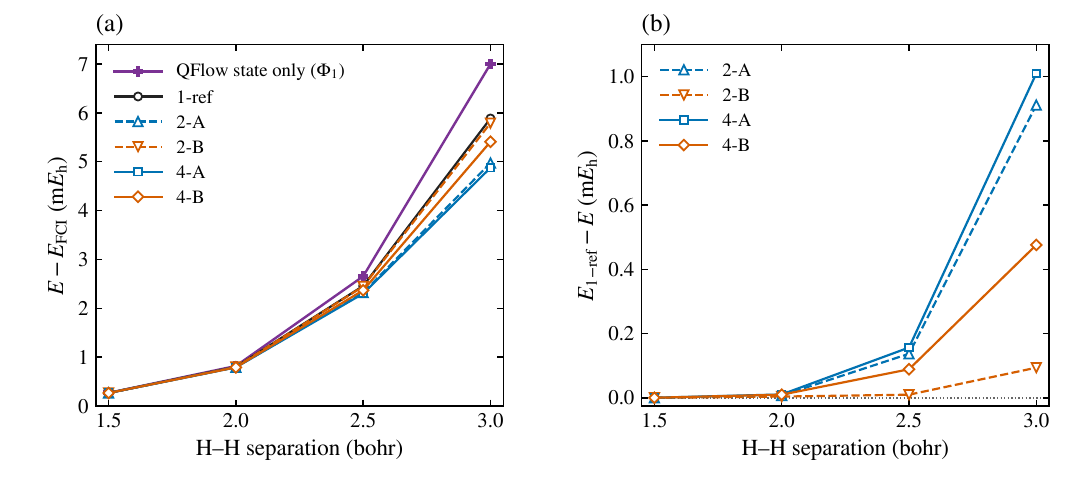}
\caption{Reference-set dependence of DS-QFlow for the linear H$_6$ chain in the STO-3G basis after 20 sweeps per reference. (a) Energy errors relative to full configuration interaction (FCI). The purple curve shows the error of the reconstructed
QFlow state generated from the parent determinant $\lvert\Phi_1\rangle$.
(b) Energy lowering relative to the one-reference DS-QFlow calculation,
$E_{\mathrm{1\text{-}ref}}-E$. Reference sets are defined in Table~\ref{tab:h6_refs}}
\label{fig:h6_accuracy}
\end{figure*}
At the shortest separation, $R=1.5$ bohr, the DS-QFlow energy errors are nearly indistinguishable across the reference sets. Reference selection becomes more important as the chain is stretched [Fig.~\ref{fig:h6_accuracy}(a)]. At $R=3.0$~bohr, variationally mixing the baseline determinant with its reconstructed QFlow state (one-reference DS-QFlow) lowers the energy by 1.1~m$E_{\mathrm h}$ relative to the QFlow state alone. Adding a second determinant and its companion produces very different gains depending on which determinant is chosen. The 2-A lowers the energy by a further 0.9~m$E_{\mathrm h}$, whereas 2-B lowers it by only 0.1~m$E_{\mathrm h}$ [Fig.~\ref{fig:h6_accuracy}(b)]. The single-pair substitution in 2-A provides a more useful variational direction than the complete occupation reversal in 2-B, illustrating how reference composition significantly affects accuracy. 

Adding two additional references to each two-reference set further lowers the energies. The improvement is small for the A series and larger for the B series. Once a good reference is included, much of the correlation is captured, and additional references and QFlow states add only small improvements. However,  when the initial choice is poorer, additional states have more correlation to recover. Still, this is not enough to overtake a smaller, better-chosen space, as the 4-A set gives the smallest error at every sampled separation. At $R=3.0$ bohr, the 4-A reference set lowers the energy by about 1.0~m$E_{\mathrm h}$ relative to one-reference DS-QFlow, leaving an error of 4.9~m$E_{\mathrm h}$ relative to FCI.

\subsection{N$_2$ bond stretching: symmetric and asymmetric dual-space expansion}
\label{subsec:N2}
The N$_2$ bond stretch is used to test two ways of expanding the DS-QFlow space. In the \emph{symmetric} expansion, each added parent determinant is accompanied by its reconstructed QFlow companion, so the bare and correlated sectors grow together in a 1:1 correspondence. In the \emph{asymmetric} expansion, the two sectors are varied independently.
The cumulative sets in Fig.~\ref{fig:n2_references} are generated by transferring electron pairs from bonding orbitals to their antibonding partners.

\begin{figure*}[t]
\centering
\includegraphics[width=0.9\textwidth]{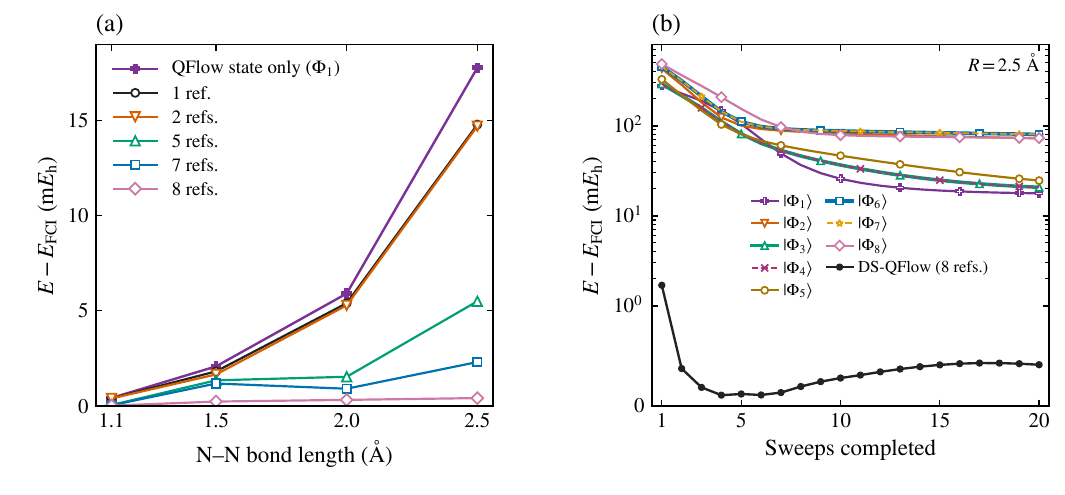}
\caption{Reference-space expansion and sweep histories for N$_2$ in
the STO-6G $(6e,6o)$ target space. (a) FCI-relative energy errors after 20 sweeps per reference as a function of N--N bond length. The purple curve shows the error of the reconstructed QFlow state generated from $\lvert\Phi_1\rangle$. The remaining curves show DS-QFlow results for the indicated reference sets. (b) Sweep histories at $R=2.5$~\AA{} for the eight-reference calculation. Colored curves show the errors of the individual QFlow states associated with the parent determinants in Fig.~\ref{fig:n2_references}. The black curve shows the DS-QFlow error. The trajectories associated with $\Phi_3$ and $\Phi_4$ coincide to numerical precision, as do those associated with $\Phi_6$ and $\Phi_7$. The vertical axis in (b) is linear up to 1~m$E_{\mathrm h}$ and logarithmic above it.}
\label{fig:n2_accuracy}
\end{figure*}

Figure~\ref{fig:n2_accuracy}(a) shows the FCI-relative energy errors after 20 sweeps per reference when every retained parent is paired with its QFlow companion. At the longest separation, $R=2.5$~\AA, adding the $\sigma$-promoted determinant $\lvert\Phi_2\rangle$ and its correlated QFlow state produces a small energy gain. The largest reduction between successive sets occurs when the five-reference space adds $\lvert\Phi_3\rangle$ through $\lvert\Phi_5\rangle$ and their correlated states. These configurations promote one or both $\pi$ pairs and lower the error from 14.7 to 5.5~m$E_{\mathrm h}$. At this separation, the eight-reference set reduces the error by approximately 97\% relative to the one-reference DS-QFlow result. Its errors are below 1~m$E_{\mathrm h}$ at all four bond lengths.
At each bond length, the smaller Hamiltonian and overlap
matrices match the corresponding principal submatrices of the
eight-reference calculation. The overlap cutoff retains all
variational directions, so the lowest Ritz energy is nonincreasing
as the reference space is enlarged along this sequence.

The same eight-reference calculation also shows what coupling contributes beyond any single QFlow state. After 20 sweeps, the error of the individual QFlow states is 17-80 ~m$E_{\mathrm h}$, as seen in Fig.~\ref{fig:n2_accuracy}. When coupled through the DS-QFlow framework, the coupled error falls below 1~m$E_{\mathrm h}$ by sweep 2 and reaches its minimum at sweep 4. Successive sweeps update the reconstructed states entering the diagonalization, allowing the coupled energy to rise or fall as the variational space changes.

\begin{figure}[t]
\centering
\includegraphics[width=\columnwidth]{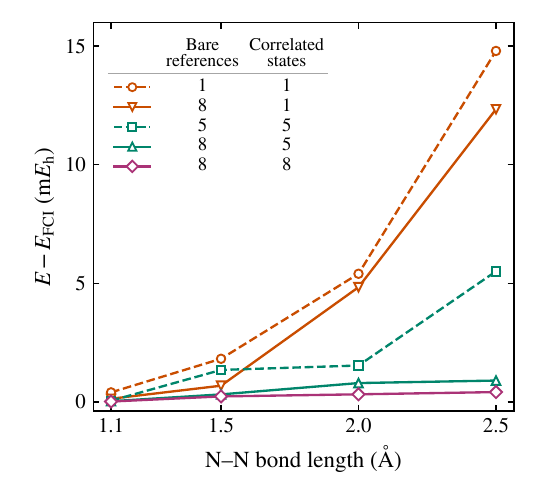}
\caption{FCI-relative energy errors for N$_2$ as a function of bond length for selected subsets of the eight-reference DS-QFlow space after 20 sweeps. The legend gives the numbers of bare reference determinants and reconstructed QFlow states retained in each subset. Within each sector, states are retained in the order of their parent determinants in Fig.~\ref{fig:n2_references}.}
\label{fig:n2_bare_correlated}
\end{figure}

The individual-state errors in Fig.~\ref{fig:n2_accuracy}(b) guided the choice of states for the reduced correlated space in the asymmetric expansion analysis. At $R=2.5$~\AA ~ and sweep 20, the states generated from $\lvert\Phi_1\rangle$ through $\lvert\Phi_5\rangle$ have the five lowest individual errors. The same parent labels were used to select the correlated states at each bond length for the fixed-state comparisons in Fig.~\ref{fig:n2_bare_correlated}, following the procedure described in Sec.~\ref{subsec:fixed_state_comparisons}.

Adding either bare determinants or correlated QFlow states introduces additional variational degrees of freedom and can therefore lower the DS-QFlow energy. Which sector should be enlarged, however, depends on the correlation regime and on the available quantum resources. Adding additional bare determinants is the cheaper of the two options, but energy improvement depends on what correlation the retained QFlow companions already supply. At short bond lengths, where correlation is weaker, the principal QFlow companion already captures most of the missing dynamical correlation. Adding a few bare determinants is more beneficial than adding a few additional companions. At stretched geometries, where static correlation is stronger, the largest improvements come from increasing both sectors together rather than expanding only one. In this correlation regime, a selective correlated space can still perform well in the DS-QFlow framework once the bare sector is large enough. At $R=2.5$~\AA, expanding the bare space from five to eight determinants while retaining the same five correlated states reduces the error by approximately 84\%. With all eight bare determinants, those five correlated states already yield sub-millihartree accuracy at all four sampled bond lengths.



\subsection{Hubbard model: large reference space expansion and ground-state character}
\label{subsec:Hubbard}
\begin{figure}[t]
\centering
\includegraphics[width=\columnwidth]{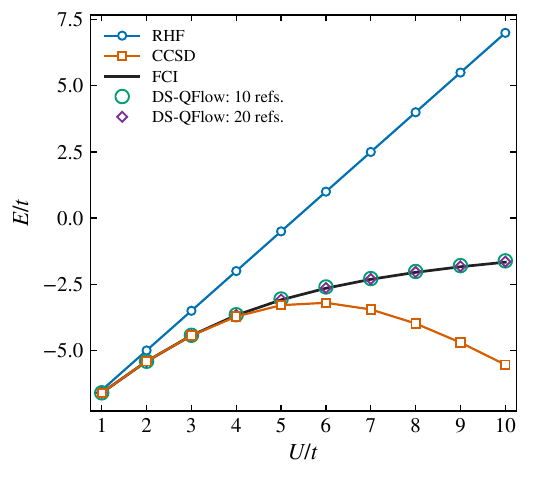}
\caption{Total energies $E/t$ of the half-filled six-site Hubbard ring for $U/t=1$--10. Solid lines connect the restricted Hartree--Fock (RHF), coupled-cluster singles and doubles (CCSD), and full configuration interaction (FCI) energies. Open circles and diamonds show the 10- and 20-reference DS-QFlow energies, respectively, after 20 sweeps per reference.}
\label{fig:hubbard_total_energies}
\end{figure}

The half-filled six-site Hubbard ring extends the molecular benchmarks to larger reference sets and a systematic scan of interaction strength. As $U/t$ increases, on-site repulsion becomes more important relative to electron hopping, making the ground state increasingly difficult to describe with a single reference. Figure~\ref{fig:hubbard_total_energies}
compares the total energies
from the 10- and 20-reference DS-QFlow calculations with RHF, coupled-cluster singles and doubles (CCSD), and FCI. The RHF energy rises more rapidly than the FCI energy as $U/t$ increases. The CCSD energy falls below FCI at the sampled points from $U/t=3$ onward, reaching a deviation of $-3.87t$ at $U/t=10$. This deterioration of CCSD at stronger interactions is consistent with previous results for the half-filled six-site Hubbard ring~\cite{CoveneyTew2023}. Both DS-QFlow series closely track the FCI energies on the scale of the total-energy plot throughout the scan.

\begin{figure}[t]
\centering
\includegraphics[width=\columnwidth]{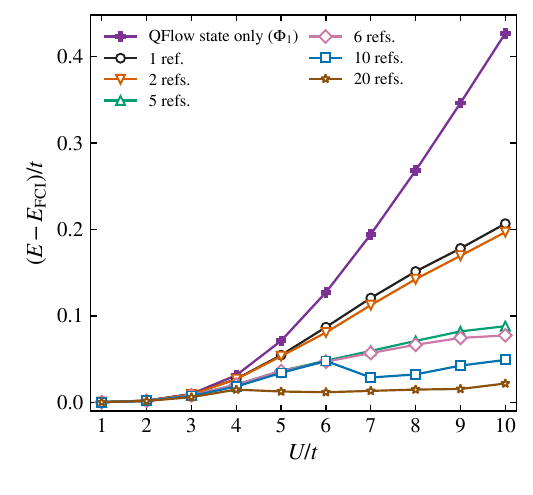}
\caption{FCI-relative energy errors $(E-E_{\mathrm{FCI}})/t$ for
the Hubbard ring after 20 sweeps per reference. The purple curve,
labeled QFlow state only ($\Phi_1$), shows the error of the
reconstructed state generated from the parent determinant $\lvert\Phi_1\rangle$. The remaining curves show DS-QFlow errors for the reference sets defined in Table~\ref{tab:hubbard_refs}.}
\label{fig:hubbard_error}
\end{figure}

To quantify the differences between the DS-QFlow and FCI, Fig.~\ref{fig:hubbard_error} compares the FCI-relative energy errors of the individual QFlow state and the selected DS-QFlow reference sets. 
The benefit of the enlarged space is particularly pronounced at strong interaction as seen in Fig.~\ref{fig:hubbard_error}. At $U/t=10$, variationally mixing the reconstructed QFlow state with its parent determinant $\lvert\Phi_1\rangle$ reduces $(E-E_{\mathrm{FCI}})/t$ from 0.43 to 0.21. Expanding the coupled space to 20 references reduces the remaining error by approximately 90\%. At every sampled interaction strength, the 20-reference DS-QFlow calculation has errors of less than $0.022t$ relative to FCI. 

Table~\ref{tab:hubbard_fixed_states} separates the 10$\to$20 reference improvement into double- and triple-pair contributions using fixed states from the 20-reference calculation after the final sweep. Adding the nine double-pair-substituted determinants and their companions to the 10-reference subset forms the 19-reference space. These additions account for more than 85\% of the energy lowering from 10 to 20 references at all three interaction strengths. The remaining lowering comes from adding the triple-pair-substituted determinant and its companion.

\begin{table}[tbp]
\centering
\small
\caption{FCI-relative errors for nested subsets of the final 20-reference DS-QFlow space. All subsets use the parent determinants
and reconstructed companions from of the 20-reference set calculation after 20 
sweeps. The 19-reference subset includes the nine double-pair substitutions in addition to the 10-reference subset.}
\label{tab:hubbard_fixed_states}
\begin{tabular}{@{}lccc@{}}
\toprule
Reference set & \multicolumn{3}{c}{$(E-E_{\mathrm{FCI}})/t$} \\
\cmidrule(lr){2-4}
 & $U/t=6$ & $U/t=8$ & $U/t=10$ \\
\midrule
10-ref & 0.0477 & 0.0322 & 0.0490 \\
19-ref & 0.0121 & 0.0158 & 0.0254 \\
20-ref & 0.0116 & 0.0146 & 0.0216 \\
\bottomrule
\end{tabular}
\end{table}

\begin{figure}[t]
\centering
\includegraphics[width=\columnwidth]{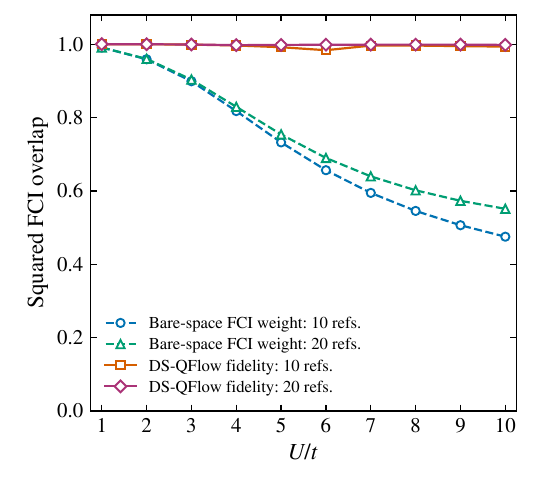}
\caption{Bare-space FCI projection weights and DS-QFlow fidelities for the 10- and 20-reference calculations on the half-filled six-site Hubbard ring. Dashed curves show the projection weights of the bare reference spaces. Solid curves show the fidelities of
the corresponding last-sweep DS-QFlow ground states.}
\label{fig:hubbard_ground_state}
\end{figure}

Energy errors alone do not show whether the improvement comes from reweighting bare closed-shell determinants or from new directions introduced by the correlated states. 
To assess ground-state character, Fig.~\ref{fig:hubbard_ground_state} compares the FCI projection weights of the bare reference spaces with the fidelities of the corresponding DS-QFlow ground states
at sweep 20. For a bare reference space $\mathcal{P}$ spanned by $N_r$ orthonormal parent determinants, the projection weight is
\begin{equation}
W_{\mathcal{P}} =
\sum_{I=1}^{N_r}
\left|\langle\Phi_I|\Psi_{\mathrm{FCI}}\rangle\right|^2.
\end{equation}
This weight is the maximum squared overlap with the FCI ground state attainable by a normalized state in $\mathcal{P}$. The fidelity of the normalized DS-QFlow ground state is
\begin{equation}
F =
\left|
\langle\Psi_{\mathrm{FCI}}|
\Psi_{\mathrm{DS\text{-}QFlow}}\rangle
\right|^2.
\end{equation}

As $U/t$ increases, the FCI projection weights decline for both bare reference sets, confirming that the closed-shell determinant reference sector captures a decreasing fraction of the exact ground state. The DS-QFlow fidelities, however, remain close to unity. At $U/t=10$, the complete bare closed-shell space has an FCI projection weight of 0.55, and the corresponding DS-QFlow state reaches a fidelity of 0.998. The QFlow states introduce correlations of the FCI wave function that the reference determinant space cannot capture alone, such as those in the strongly correlated regime.  

\begin{figure*}[!t]
\centering
\includegraphics[width=\textwidth]{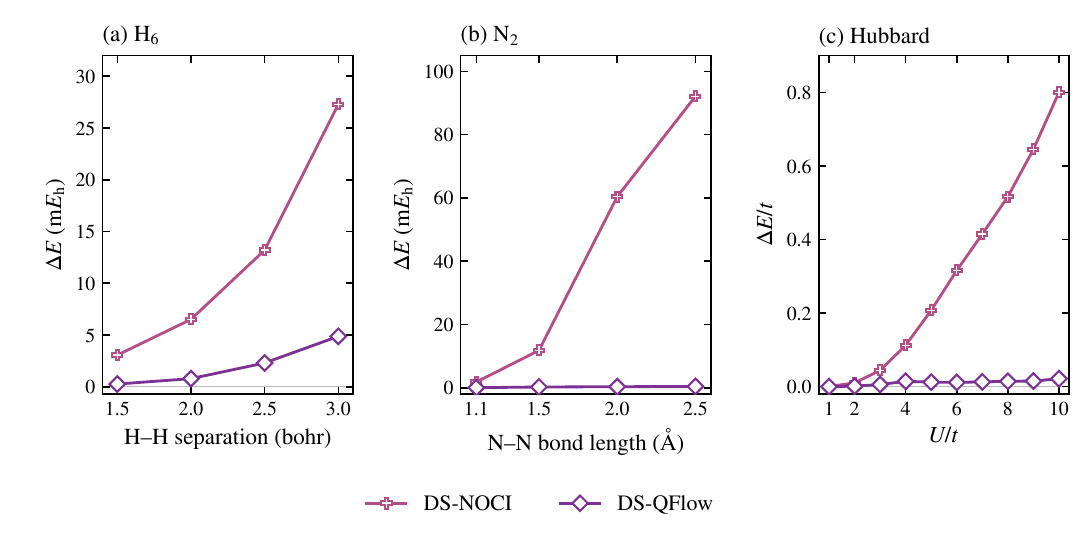}
\caption{FCI-relative energy errors $\Delta E=E-E_{\mathrm{FCI}}$ for
DS-NOCI and DS-QFlow in (a) the linear H$_6$ chain with
the four-reference 4-A manifold, (b) N$_2$ with eight references, and
(c) the half-filled six-site Hubbard ring with 20 references. Molecular
errors are reported in m$E_{\mathrm h}$ and Hubbard errors as
$\Delta E/t$.}
\label{fig:subspace_model}
\end{figure*}

\subsection{Comparing dual-space approaches}
DS-NOCI and DS-QFlow combine parent reference determinants and correlated states in a common variational space. In DS-QFlow, the correlated states are generated through reference-specific QFlow calculations. In our previous work ~\cite{abraham2026toward}, DS-NOCI was compared with reference-only NOCI and correlated-only NOQE~\cite{baek2023noqe} for H$_6$ and N$_2$. For the cases
considered, DS-NOCI yielded lower FCI-relative errors than either
approach. Here, we compare DS-QFlow directly with DS-NOCI to examine
the effect of the correlated-state construction on the dual-space
results.

For the H$_6$ DS-NOCI calculations, the correlated states are
constructed from fixed, reference-specific MP2 amplitudes. For
N$_2$, they are constructed using doubles-only, level-shifted MP2
amplitudes with a denominator shift of $0.2\,E_{\mathrm h}$ and no
subsequent amplitude optimization. For the Hubbard ring, the DS-NOCI
calculations use a linear-gap MP2 variant.

Figure~\ref{fig:subspace_model} compares the FCI-relative energy errors
using the reference sets that gave the lowest DS-QFlow errors among
those examined in the preceding analyses: the 4-A set for H$_6$, the
eight-reference set for N$_2$, and the 20-reference set for the
Hubbard ring. Across the three benchmarks, DS-QFlow gives lower FCI-relative errors
than DS-NOCI at every sampled geometry and interaction strength. For
H$_6$, the difference becomes more pronounced as the chain is stretched.
For N$_2$, DS-QFlow maintains sub-millihartree accuracy at all four bond
lengths; at $R=2.5$~\AA, its error is $0.411$~m$E_{\mathrm h}$, compared
with $92.1$~m$E_{\mathrm h}$ for DS-NOCI. A similar improvement is
observed for the Hubbard ring, where the DS-QFlow and DS-NOCI errors
at $U/t=10$ are $0.0216t$ and $0.800t$, respectively. DS-QFlow remains
within $0.022t$ of FCI throughout the sampled interaction range. These
results show that, for the selected reference manifolds, QFlow-generated
states support an accurate dual-space description across the molecular
and Hubbard benchmarks.

\section{conclusion}
We developed dual-space quantum flow (DS-QFlow) to combine the
correlation information obtained from independent, reference-specific
optimizations in reduced active spaces. The method reconstructs
correlated states in the target space and couples them variationally
with the bare reference determinants. The benchmarks show that DS-QFlow accuracy depends on which parent configurations are retained and the additional directions supplied by their reconstructed companions. 

In the stretched H$_6$ chain,
changing a single determinant and its associated QFlow state
substantially affected the energy gain at fixed reference count, showing that reference composition, not just reference count, can significantly affect the accuracy. 
In N$_2$, symmetric enlargement of paired bare and correlated sets recovered sub-millihartree accuracy at stretched geometries. In addition, for N$_2$, fixed-state comparisons showed that the bare and correlated sectors can be selected independently. Combining eight bare determinants
with five selected QFlow states yielded sub-millihartree energy errors
at all four sampled bond lengths. This result motivates retaining a
broader reference space and generating correlated states selectively.
When the subset can be identified in advance, this strategy would
require fewer reference-specific optimizations and fewer target-space
matrix elements involving correlated states. Finally, in the
half-filled six-site Hubbard ring, DS-QFlow maintained high fidelity
with the full configuration interaction ground state across the
interaction range, recovering substantial ground-state character
outside the bare closed-shell space. Comparison with DS-NOCI further highlights the role of the correlated
states within the dual-space construction. For the selected reference
manifolds, DS-QFlow yields lower FCI-relative errors across all sampled
geometries and interaction strengths. These results demonstrate that
reference-specific QFlow calculations can provide effective correlated
states for dual-space diagonalization in both molecular and Hubbard
model applications.


The next steps for an efficient quantum implementation of the DS-QFlow approach include 
selection criteria that can rank candidate references and companions before full target-space matrix assembly and developing resource estimates for the Hamiltonian and overlap measurements at a
target accuracy.

\begin{acknowledgments}
This material is based upon work supported by the ``Embedding QC into Many-body Frameworks for Strongly Correlated Molecular and Materials Systems''  project, which is funded by the U.S. Department of Energy, Office of Science, Office of Basic Energy Sciences, the Division of Chemical Sciences, Geosciences, and Biosciences (under FWP 72689) and by the Quantum Algorithms and Architecture for Domain Science Initiative (QuAADS), under the Laboratory Directed Research and Development (LDRD) Program at Pacific Northwest National Laboratory (PNNL). NPB and BJ acknowledge support by the U.S. Department of Energy, Office of Science,
Basic Energy Sciences, Division of Materials Sciences and
Engineering, Theoretical Condensed Matter Physics Program, FWP 83557.
PNNL is operated by Battelle for the U.S. Department of Energy under Contract DE-AC05-76RL01830.
VA and BP acknowledge the support from the Early Career Research Program by the U.S. Department of Energy, Office of Science, under Grant No. FWP 83466.
This work used resources from the PNNL.

\end{acknowledgments}

\bibliography{library_revised}

@article {Aspuru-Guzik2005,
	author = {Aspuru-Guzik, A. and Dutoi, A. D. and Love, P. J. and Head-Gordon, M.},
	title = {Simulated Quantum Computation of Molecular Energies},
	volume = {309},
	number = {5741},
	pages = {1704--1707},
	year = {2005},
	doi = {10.1126/science.1113479},
	journal = {Science}
}

@article{peruzzo2014vqe,
  author  = {Peruzzo, Alberto and McClean, Jarrod and Shadbolt, Peter and Yung, Man-Hong and Zhou, Xiao-Qi and Love, Peter J. and Aspuru-Guzik, Al{\'a}n and O'Brien, Jeremy L.},
  title   = {A Variational Eigenvalue Solver on a Photonic Quantum Processor},
  journal = {Nature Communications},
  volume  = {5},
  pages   = {4213},
  year    = {2014},
  doi     = {10.1038/ncomms5213}
}

@article{mcclean2016theory,
  author  = {McClean, Jarrod R. and Romero, Jonathan and Babbush, Ryan and Aspuru-Guzik, Al{\'a}n},
  title   = {The Theory of Variational Hybrid Quantum-Classical Algorithms},
  journal = {New Journal of Physics},
  volume  = {18},
  pages   = {023023},
  year    = {2016},
  doi     = {10.1088/1367-2630/18/2/023023}
}

@article{huggins2020nonorthogonal,
  author  = {Huggins, William J. and Lee, Joonho and Baek, Unpil and O'Gorman, Bryan and Whaley, K. Birgitta},
  title   = {A Non-Orthogonal Variational Quantum Eigensolver},
  journal = {New Journal of Physics},
  volume  = {22},
  pages   = {073009},
  year    = {2020},
  doi     = {10.1088/1367-2630/ab867b}
}

@article{baek2023noqe,
  author  = {Baek, Unpil and Hait, Diptarka and Shee, James and Leimkuhler, Oskar and Huggins, William J. and Stetina, Torin F. and Head-Gordon, Martin and Whaley, K. Birgitta},
  title   = {Say NO to Optimization: A Nonorthogonal Quantum Eigensolver},
  journal = {PRX Quantum},
  volume  = {4},
  pages   = {030307},
  year    = {2023},
  doi     = {10.1103/PRXQuantum.4.030307}
}

@article{zheng2024gcim,
  author  = {Zheng, Muqing and Peng, Bo and Li, Ang and Yang, Xiu and Kowalski, Karol},
  title   = {Unleashed from Constrained Optimization: Quantum Computing for Quantum Chemistry Employing Generator Coordinate Inspired Method},
  journal = {npj Quantum Information},
  volume  = {10},
  pages   = {127},
  year    = {2024},
  doi     = {10.1038/s41534-024-00916-8}
}

@article{zheng2023quantum,
  title={Quantum algorithms for generator coordinate methods},
  author={Zheng, Muqing and Peng, Bo and Wiebe, Nathan and Li, Ang and Yang, Xiu and Kowalski, Karol},
  journal={Physical Review Research},
  volume={5},
  number={2},
  pages={023200},
  year={2023},
  publisher={APS}
}

@article{thom2009hartreefock,
  author  = {Thom, Alex J. W. and Head-Gordon, Martin},
  title   = {Hartree--Fock Solutions as a Quasidiabatic Basis for Nonorthogonal Configuration Interaction},
  journal = {The Journal of Chemical Physics},
  volume  = {131},
  pages   = {124113},
  year    = {2009},
  doi     = {10.1063/1.3236841}
}

@article{burton2020nocipt2,
  author  = {Burton, Hugh G. A. and Thom, Alex J. W.},
  title   = {Reaching Full Correlation through Nonorthogonal Configuration Interaction: A Second-Order Perturbative Approach},
  journal = {Journal of Chemical Theory and Computation},
  volume  = {16},
  number  = {9},
  pages   = {5586--5600},
  year    = {2020},
  doi     = {10.1021/acs.jctc.0c00468}
}

@article{kowalski2023qflow,
  author  = {Kowalski, Karol and Bauman, Nicholas P.},
  title   = {Quantum Flow Algorithms for Simulating Many-Body Systems on Quantum Computers},
  journal = {Physical Review Letters},
  volume  = {131},
  pages   = {200601},
  year    = {2023},
  doi     = {10.1103/PhysRevLett.131.200601}
}

@article{kowalski2025resource,
  title={Resource-adaptive quantum flow algorithms for quantum simulations of many-body systems: sub-flow embedding procedures},
  author={Kowalski, Karol and Bauman, Nicholas P},
  journal={Molecular Physics},
  volume={123},
  number={19-20},
  pages={e2489774},
  year={2025},
  publisher={Taylor \& Francis}
}

@misc{ren2026measurementnoqe,
  author       = {Hang Ren and Yipei Zhang and Thilo Scharnhorst and K. Birgitta Whaley},
  title        = {Towards Heisenberg Scaling: Measurement-Efficient Non-Orthogonal Quantum Eigensolver},
  year         = {2026},
  eprint       = {2606.01589},
  archivePrefix= {arXiv},
  primaryClass = {quant-ph},
  doi          = {10.48550/arXiv.2606.01589}
}

@article{sundstrom2014noci,
  author  = {Eric J. Sundstrom and Martin Head-Gordon},
  title   = {Non-orthogonal configuration interaction for the calculation of multielectron excited states},
  journal = {The Journal of Chemical Physics},
  year    = {2014},
  volume  = {140},
  number  = {11},
  pages   = {114103},
  doi     = {10.1063/1.4868120}
}

@article{mayhall2014sfnoci,
  author  = {Nicholas J. Mayhall and Paul R. Horn and Eric J. Sundstrom and Martin Head-Gordon},
  title   = {Spin-flip non-orthogonal configuration interaction: a variational and almost black-box method for describing strongly correlated molecules},
  journal = {Physical Chemistry Chemical Physics},
  year    = {2014},
  volume  = {16},
  number  = {41},
  pages   = {22694--22705},
  doi     = {10.1039/C4CP02818J}
}

@article{burton2019noci,
  author  = {Hugh G. A. Burton and Alex J. W. Thom},
  title   = {General Approach for Multireference Ground and Excited States Using Nonorthogonal Configuration Interaction},
  journal = {Journal of Chemical Theory and Computation},
  year    = {2019},
  volume  = {15},
  number  = {9},
  pages   = {4851--4861},
  doi     = {10.1021/acs.jctc.9b00441}
}

@article{mcardle2020quantum,
  title={Quantum computational chemistry},
  author={McArdle, Sam and Endo, Suguru and Aspuru-Guzik, Al{\'a}n and Benjamin, Simon C and Yuan, Xiao},
  journal={Reviews of Modern Physics},
  volume={92},
  number={1},
  pages={015003},
  year={2020},
  publisher={APS}
}

@article{daley2022practical,
  title={Practical quantum advantage in quantum simulation},
  author={Daley, Andrew J and Bloch, Immanuel and Kokail, Christian and Flannigan, Stuart and Pearson, Natalie and Troyer, Matthias and Zoller, Peter},
  journal={Nature},
  volume={607},
  number={7920},
  pages={667--676},
  year={2022},
  publisher={Nature Publishing Group UK London}
}

@article{romero2018strategies,
  title={Strategies for quantum computing molecular energies using the unitary coupled cluster ansatz},
  author={Romero, J. and Babbush, R. and McClean, J. R. and Hempel, C. and Love, P. J. and Aspuru-Guzik, A.},
  journal="Quantum Sci. Technol.",
  volume={4},
  number={1},
  pages={014008},
  year={2018},
  publisher={IOP Publishing},
  doi = {10.1088/2058-9565/aad3e4}
}

@article{Kandala2017,
	Author = {Abhinav Kandala and Antonio Mezzacapo and Kristan Temme and Maika Takita and Markus Brink and Jerry M. Chow and Jay M. Gambetta},
	Journal = {Nature},
	Pages = {242-246},
	Title = {Hardware-efficient variational quantum eigensolver for small molecules and quantum magnets},
	Volume = {549},
	Year = {2017}}

@article{Kandala2019,
  doi = {10.1038/s41586-019-1040-7},
  url = {https://doi.org/10.1038/s41586-019-1040-7},
  year = {2019},
  month = mar,
  publisher = {Springer Science and Business Media {LLC}},
  volume = {567},
  number = {7749},
  pages = {491--495},
  author = {Abhinav Kandala and Kristan Temme and Antonio D. C{\'{o}}rcoles and Antonio Mezzacapo and Jerry M. Chow and Jay M. Gambetta},
  title = {Error mitigation extends the computational reach of a noisy quantum processor},
  journal = {Nature}
}

@article{abraham2026toward,
  title={Toward Resilient Many-Body Formulations under Incomplete Correlation Models: A Dual-Space Variational Formulation},
  author={Abraham, Vibin and Jayee, Bhumika and Peng, Bo and Bauman, Nicholas P and Kowalski, Karol},
  journal={arXiv preprint arXiv:2609.04387},
  year={2026}
}

@article{izmaylov2026classical,
  title={Classical Active-Space Hybrid Quantum Subspace Expansion (CASH-QSE): Quantum Corrections without Remeasuring the Classically Calculable Energy},
  author={Izmaylov, Artur F},
  journal={arXiv preprint arXiv:2609.08170},
  year={2026}
}

@article{kowalski2021dimensionality,
  title={Dimensionality reduction of the many-body problem using coupled-cluster subsystem flow equations: Classical and quantum computing perspective},
  author={Kowalski, Karol},
  journal={Physical Review A},
  volume={104},
  number={3},
  pages={032804},
  year={2021},
  publisher={APS}
}

@article{10.1021/acs.jpclett.6c02025,
    author = {Bauman, Nicholas P. and Panyala, Ajay and Liu, Chenxu and Zheng, Muqing and Wang, Meng and Kowalski, Karol},
    title = {Quantum Information Harvesting with the Parallel Quantum
Flow Algorithm},
    journal = {The Journal of Physical Chemistry Letters},
    year = {2026},
    month = {09},
    issn = {1948-7185},
    doi = {10.1021/acs.jpclett.6c02025},
    url = {https://doi.org/10.1021/acs.jpclett.6c02025},
}

@incollection{feynman2018simulating,
  title={Simulating physics with computers},
  author={Feynman, Richard P},
  booktitle={Feynman and computation},
  pages={133--153},
  year={2018},
  publisher={cRc Press}
}

@article{lloyd1996universal,
  title={Universal quantum simulators},
  author={Lloyd, Seth},
  journal={Science},
  volume={273},
  number={5278},
  pages={1073--1078},
  year={1996},
  publisher={American Association for the Advancement of Science}
}

@article{jayee2026sd,
  author = {Jayee, B. and Myers, N. M. and Song, D. and Bylaska, E. J. and Kowalski, K. and Bauman, N. P.},
  title = {Quantum flow algorithm: Quantum simulations of chemical systems using reduced quantum resources and constant depth quantum circuits},
  journal = {J. Chem. Phys.},
  volume = {165},
  number = {20},
  pages = {201101},
  year = {2026},
  doi = {10.1063/5.0342621}
}

@article{childs2009universal,
  title={Universal computation by quantum walk},
  author={Childs, Andrew M},
  journal={Physical review letters},
  volume={102},
  number={18},
  pages={180501},
  year={2009},
  publisher={APS}
}

@book{nielsen2010quantum,
  title={Quantum computation and quantum information},
  author={Nielsen, Michael A and Chuang, Isaac L},
  year={2010},
  publisher={Cambridge university press}
}

@article{cirac2012goals,
  title={Goals and opportunities in quantum simulation},
  author={Cirac, J Ignacio and Zoller, Peter},
  journal={Nature physics},
  volume={8},
  number={4},
  pages={264--266},
  year={2012},
  publisher={Nature Publishing Group UK London}
}

@article{georgescu2014quantum,
  title={Quantum simulation},
  author={Georgescu, Iulia M and Ashhab, Sahel and Nori, Franco},
  journal={Reviews of Modern Physics},
  volume={86},
  number={1},
  pages={153--185},
  year={2014},
  publisher={APS}
}

@article{gross2017quantum,
  title={Quantum simulations with ultracold atoms in optical lattices},
  author={Gross, Christian and Bloch, Immanuel},
  journal={Science},
  volume={357},
  number={6355},
  pages={995--1001},
  year={2017},
  publisher={American Association for the Advancement of Science}
}

@article{babbush2018low,
  title={Low-depth quantum simulation of materials},
  author={Babbush, Ryan and Wiebe, Nathan and McClean, Jarrod and McClain, James and Neven, Hartmut and Chan, Garnet Kin-Lic},
  journal={Physical Review X},
  volume={8},
  number={1},
  pages={011044},
  year={2018},
  publisher={APS}
}

@article{low2019hamiltonian,
  title={Hamiltonian simulation by qubitization},
  author={Low, Guang Hao and Chuang, Isaac L},
  journal={Quantum},
  volume={3},
  pages={163},
  year={2019},
  publisher={Verein zur F{\"o}rderung des Open Access Publizierens in den Quantenwissenschaften}
}

@article{altman2021quantum,
  title={Quantum simulators: Architectures and opportunities},
  author={Altman, Ehud and Brown, Kenneth R and Carleo, Giuseppe and Carr, Lincoln D and Demler, Eugene and Chin, Cheng and DeMarco, Brian and Economou, Sophia E and Eriksson, Mark A and Fu, Kai-Mei C and others},
  journal={PRX quantum},
  volume={2},
  number={1},
  pages={017003},
  year={2021},
  publisher={APS}
}

@article{alexeev2024quantum,
  title={Quantum-centric supercomputing for materials science: A perspective on challenges and future directions},
  author={Alexeev, Yuri and Amsler, Maximilian and Barroca, Marco Antonio and Bassini, Sanzio and Battelle, Torey and Camps, Daan and Casanova, David and Choi, Young Jay and Chong, Frederic T and Chung, Charles and others},
  journal={Future Generation Computer Systems},
  volume={160},
  pages={666--710},
  year={2024},
  publisher={Elsevier}
}

@article{tkachenko2025beyond,
  title={Beyond real: alternative unitary cluster Jastrow models for molecular electronic structure calculations on near-term quantum computers},
  author={Tkachenko, Nikolay V and Ren, Hang and Billings, Wendy M and Tomann, Rebecca and Whaley, K Birgitta and Head-Gordon, Martin},
  journal={Chemical Science},
  volume={16},
  number={47},
  pages={22299--22313},
  year={2025},
  publisher={The Royal Society of Chemistry}
}

@article{ren2026error,
  title={Error-mitigated nonorthogonal quantum eigensolver via shadow tomography},
  author={Ren, Hang and Zhang, Yipei and Billings, Wendy M and Tomann, Rebecca and Tkachenko, Nikolay V and Kang, Mingyu and Head-Gordon, Martin and Whaley, K Birgitta},
  journal={Physical Review Research},
  volume={8},
  number={1},
  pages={013268},
  year={2026},
  publisher={APS}
}

@article{huang2020predicting,
  title={Predicting many properties of a quantum system from very few measurements},
  author={Huang, Hsin-Yuan and Kueng, Richard and Preskill, John},
  journal={Nature Physics},
  volume={16},
  number={10},
  pages={1050--1057},
  year={2020},
  publisher={Nature Publishing Group UK London}
}

@article{malmqvist1986calculation,
  title={Calculation of transition density matrices by nonunitary orbital transformations},
  author={Malmqvist, Per {\AA}ke},
  journal={International journal of quantum chemistry},
  volume={30},
  number={4},
  pages={479--494},
  year={1986},
  publisher={Wiley Online Library}
}

@article{jimenez2013multi,
  title={Multi-component symmetry-projected approach for molecular ground state correlations},
  author={Jim{\'e}nez-Hoyos, Carlos A and Rodr{\'\i}guez-Guzm{\'a}n, R and Scuseria, Gustavo E},
  journal={The Journal of chemical physics},
  volume={139},
  number={20},
  year={2013},
  publisher={AIP Publishing}
}

@article{sun2024selected,
  title={Selected nonorthogonal configuration interaction with compressed single and double excitations},
  author={Sun, Chong and Gao, Fei and Scuseria, Gustavo E},
  journal={Journal of Chemical Theory and Computation},
  volume={20},
  number={9},
  pages={3741--3748},
  year={2024},
  publisher={ACS Publications}
}

@article{yost2016size,
  title={Size consistent formulations of the perturb-then-diagonalize M{\o}ller-Plesset perturbation theory correction to non-orthogonal configuration interaction},
  author={Yost, Shane R and Head-Gordon, Martin},
  journal={The Journal of chemical physics},
  volume={145},
  number={5},
  year={2016},
  publisher={AIP Publishing}
}

@article{seif2023shadow,
  title={Shadow distillation: Quantum error mitigation with classical shadows for near-term quantum processors},
  author={Seif, Alireza and Cian, Ze-Pei and Zhou, Sisi and Chen, Senrui and Jiang, Liang},
  journal={PRX Quantum},
  volume={4},
  number={1},
  pages={010303},
  year={2023},
  publisher={APS}
}

@article{Hubbard1963,
  author  = {Hubbard, J.},
  title   = {Electron correlations in narrow energy bands},
  journal = {Proc. R. Soc. Lond. A},
  year    = {1963},
  volume  = {276},
  pages   = {238--257},
  doi     = {10.1098/rspa.1963.0204}
}

@article{CoveneyTew2023,
  author  = {Coveney, Christopher J. N. and Tew, David P.},
  title   = {A Regularized Second-Order Correlation Method from
             {Green's} Function Theory},
  journal = {J. Chem. Theory Comput.},
  year    = {2023},
  volume  = {19},
  pages   = {3915--3928},
  doi     = {10.1021/acs.jctc.3c00246}
}

@article{weaving2025contextual,
  title={Contextual subspace variational quantum eigensolver calculation of the dissociation curve of molecular nitrogen on a superconducting quantum computer},
  author={Weaving, Tim and Ralli, Alexis and Love, Peter J and Succi, Sauro and Coveney, Peter V},
  journal={npj Quantum Information},
  volume={11},
  number={1},
  pages={25},
  year={2025},
  publisher={Nature Publishing Group UK London}
}

@article{wecker2014gate,
  title={Gate-count estimates for performing quantum chemistry on small quantum computers},
  author={Wecker, Dave and Bauer, Bela and Clark, Bryan K and Hastings, Matthew B and Troyer, Matthias},
  journal={Physical Review A},
  volume={90},
  number={2},
  pages={022305},
  year={2014},
  publisher={APS}
}

@article{wiebe2016efficient,
  title={Efficient Bayesian phase estimation},
  author={Wiebe, Nathan and Granade, Chris},
  journal={Physical Review Letters},
  volume={117},
  number={1},
  pages={010503},
  year={2016},
  publisher={APS}
}

@article{santagati2018witnessing,
  title={Witnessing eigenstates for quantum simulation of Hamiltonian spectra},
  author={Santagati, Raffaele and Wang, Jianwei and Gentile, Antonio A and Paesani, Stefano and Wiebe, Nathan and McClean, Jarrod R and Morley-Short, Sam and Shadbolt, Peter J and Bonneau, Damien and Silverstone, Joshua W and others},
  journal={Science advances},
  volume={4},
  number={1},
  pages={eaap9646},
  year={2018},
  publisher={American Association for the Advancement of Science}
}

@article{klymko2022real,
  title={Real-time evolution for ultracompact hamiltonian eigenstates on quantum hardware},
  author={Klymko, Katherine and Mejuto-Zaera, Carlos and Cotton, Stephen J and Wudarski, Filip and Urbanek, Miroslav and Hait, Diptarka and Head-Gordon, Martin and Whaley, K Birgitta and Moussa, Jonathan and Wiebe, Nathan and others},
  journal={PRX Quantum},
  volume={3},
  number={2},
  pages={020323},
  year={2022},
  publisher={APS}
}

\end{document}